\documentclass[12pt]{article}
\usepackage[margin=0.5in]{geometry}
\usepackage{amsmath,amssymb}
\usepackage{hyperref}
\hypersetup{
  pdftitle={Heterogeneous Delays Bias Bump Stability While Preserving a Continuous Attractor},
  colorlinks=true,
  linkcolor=black,
  citecolor=black,
  urlcolor=blue
}
\usepackage[authoryear,round]{natbib}

\setcitestyle{aysep={},yysep={,}}
\usepackage[labelfont=bf,labelsep=period,justification=justified]{caption}

\usepackage{graphicx}
\usepackage{microtype}
\usepackage{authblk}
\usepackage{lmodern}
\usepackage[T1]{fontenc}
\usepackage{titlesec}
\usepackage{abstract}
\usepackage{float}
\usepackage{epstopdf}
\usepackage{xcolor}
\usepackage{chngcntr}
\counterwithout{figure}{section}
\counterwithout{equation}{section}

\titleformat{\section}{\large\bfseries\sffamily}{\thesection}{1em}{}
\titleformat{\subsection}{\normalsize\bfseries\sffamily}{\thesubsection}{1em}{}
\titleformat{\subsubsection}{\normalsize\itshape\sffamily}{\thesubsubsection}{1em}{}

\title{\textbf{Heterogeneous Delays Bias Bump Stability While Preserving a Continuous Attractor}}

\author[1]{Noah Parks}
\author[1,2]{Zachary P. Kilpatrick}

\affil[1]{Department of Applied Mathematics, University of Colorado Boulder, Boulder, CO}
\affil[2]{NSF-Simons National Institute for Theory and Mathematics in Biology, Chicago, IL}

\date{}

\begin{document}
\maketitle

\begin{abstract}
Propagation delays arise in neural circuits from the finite speed of membrane and synaptic signaling. Circuit models typically take delays to be uniform or to depend on the distance between neurons, which preserves translation symmetry. However, the heterogeneous topography of neural architecture may impose more intricate propagation delay relationships. We study a neural field whose coupling delay depends on the positions of both presynaptic and postsynaptic neurons, and we ask how this heterogeneity affects the encoding of continuous variables in bump attractors. The form of stationary bumps is unaffected, but their local stability is. To study these effects, we linearize the interface equations to obtain a delay differential equation system tracking bump edges. For larger perturbations, a nonlinear edge flow retains the nonlinear evolution of the edge positions. The marginally stable translation mode persists, so the continuum of bumps remains, but width perturbations drive a bump along it and bias where it settles. This linear system and a Fourier-mode expansion for weak heterogeneity show that the final shift is set by the difference in delay between the bump edges. Extending a recent model of activity-dependent delays to a neural field, we study the impact of evolving delays on the local stability of bumps. When activity shortens (lengthens) the delay, bumps perturbed by a transient stimulus settle to a position further (closer) to their original position than bumps in an analogous constant delay system. These results suggest that plasticity in communication delay could make bump attractors more robust to asymmetric perturbations such as distractors, providing an adaptive mechanism for stable working memories.

\medskip
{\raggedright\noindent\textbf{Keywords:} \mbox{neural fields}, \mbox{delay differential equations}, \mbox{bump attractors}, \mbox{interface methods}, \mbox{Fourier basis expansion}\par}
\end{abstract}

\section{Introduction}
\label{sec:Introduction}
Neural circuits communicate through axons that conduct action potentials at finite speed, and synaptic processing and dendritic filtering add further lags, introducing delays into each interaction~\citep{campbell2007}. These delays shape synchrony, phase locking, traveling activity, and multistability in coupled neural oscillators and networks~\citep{crook1997,petkoski2019,roberts2019,davis2021}. In large-scale models of cortex, the delays along white matter tracts influence collective dynamics~\citep{sayli2024}. Beyond shaping dynamics, delays may also serve as a computational resource, since a delayed interaction carries the state of the network at an earlier time and so acts as a form of memory. Recurrent loops with delays can store information as multistable temporal patterns of activity~\citep{foss1996}, and in spiking networks, conduction delays allow more time-locked patterns of activity than there are neurons~\citep{izhikevich2006}. In a layered bump attractor, delayed coupling between the layers ties the bump to its earlier positions and reduces the variability of the memory~\citep{kilpatrick2015delay}.

Neural fields are a longstanding prototypical model for the activity of neural populations, approximating such systems as a continuum rather than as individual cells~\citep{wilson1973mathematical,amari1977}. In these models, an integral coupling term encodes the sign and strength of connections between neurons~\citep{coombes2005,bressloff2011}. Building on field-theoretic models of cortex that included finite axonal conduction speeds~\citep{jirsahaken1996,liley2002}, studies introduced this speed as a delay in the coupling term and showed how delays reshape the bifurcations, patterns, waves, and bumps of neural fields~\citep{hutt2003,atay2004,roxin2005,venkov2007}. Later work extended these results to more general connectivities and to rigorous stability theory~\citep{fayefaugeras2010,vangils2013,veltzfaugeras2011}, and to oscillations and waves in cortical networks~\citep{coombeslaing2009,laing2006,davis2021}. In nearly all of this work, the delay is either a single constant~\citep{coombeslaing2009,laing2006,kilpatrick2015delay,parks2026} or a function of the distance between two points, $\tau(x,y)=|x-y|/v$ for a conduction speed $v$. Both choices are translation invariant, so the coupling remains a convolution and Fourier methods apply.

\begin{figure}[t!]
    \centering
    \includegraphics[width=\textwidth]{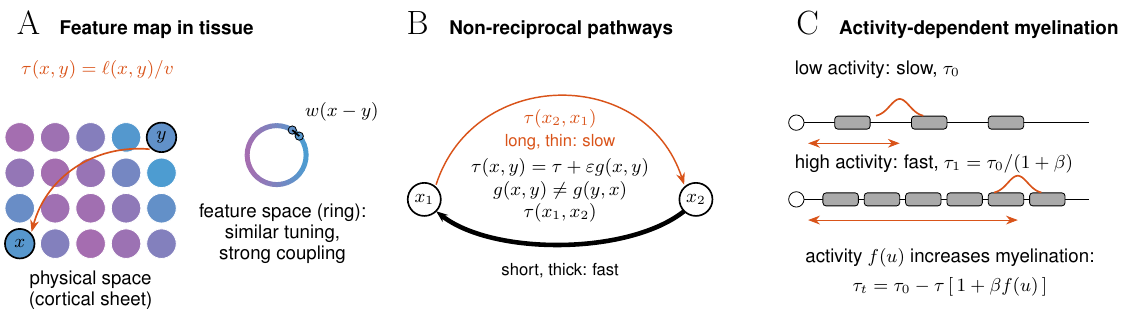}
    \caption{{\bf Physiological sources of heterogeneous delays.} {\bf A.} Feature map in tissue. The cortical sheet (physical space, left) maps onto the feature ring (feature space, right). Neurons with similar preferred features, $x$ for the postsynaptic neuron and $y$ for the presynaptic neuron (shaded by preferred feature on the ring), are strongly coupled but are joined by long-range horizontal axons of length $\ell(x,y)$ and conduction speed $v$, so the delay $\tau(x,y)$ is not a function of $x-y$ alone. {\bf B.} Non-reciprocal pathways. Axons from $x_1$ to $x_2$ and back differ in length and caliber, so the delay is not symmetric, and its heterogeneity enters the model as $\tau+\varepsilon g(x,y)$. {\bf C.} Activity-dependent myelination. Activity increases myelination and shortens delays, so a pulse travels farther in the same time along the axon of a highly active neuron (fast, $\tau_1=\tau_0/(1+\beta)$) than along that of a weakly active neuron (slow, $\tau_0$).}
    \label{fig:motivation}
\end{figure}

In real circuits, however, this uniformity and symmetry are broken. For instance, connectome-based models assign every connection its own delay, set by the length and myelination of the fiber tract that joins two regions~\citep{petkoski2019,sayli2024}. The same is true for single neurons, where the delay between two cells depends on the axon that connects them~\citep{swadlow1980,bringuier1999,girard2001}. Networks organized by feature selectivity rather than purely by spatial proximity (Fig.~\ref{fig:motivation}A) make this especially clear. If the coordinate of a ring-topology model is a preferred feature rather than a position in the tissue, the distance in feature space need not reflect distance along the axon. In primary visual cortex, long-range horizontal connections preferentially link sites of similar orientation preference that are spread across the cortical surface in patches~\citep{bosking1997}, and prefrontal cortex shows a similar patchy organization~\citep{pucak1996,watakabe2023}. The delay between neurons tuned to feature values $x$ and $y$ thus depends on the geometry of the orientation map, the myelination of the axons between them, and the local density of cells, not only on distance. Spatial heterogeneity of this kind has been studied in the connection weights of neural fields, where periodic modulation of long-range connections, motivated by the architecture of visual cortex, can make waves pulsate or fail to propagate~\citep{bressloff2001traveling,coombes2011pulsating}, and heterogeneous synapses can anchor bumps in place~\citep{kilpatrick2013wandering}. Delay heterogeneity beyond distance dependence has received less attention. Delays also need not be symmetric (Fig.~\ref{fig:motivation}B). A more faithful description is thus a neural field whose delay $\tau(x,y)$ is heterogeneous in both arguments. Such delays are hard to analyze because the symmetry that makes bumps tractable is lost, and general results give sufficient conditions for the stability of stationary states, not the dynamics near a continuum of bumps~\citep{veltzfaugeras2011}.

These considerations matter for models of working memory that rely on a fragile continuum of stable states. Continuous features such as orientation, spatial location, and heading are thought to be stored in persistent activity of recurrent cortical circuits~\citep{funahashi1989,wimmer2014bump} as the position of a localized bump of firing, sustained by excitation between similarly tuned neurons and suppression between dissimilar ones~\citep{benyishai1995,compte2000,wang2001}. Ring architectures, proposed as theories of orientation tuning and head direction~\citep{benyishai1995,zhang1996}, have since been identified in the head-direction system of the fly~\citep{seelig2015,kim2017ring} and mammals~\citep{peyrache2015,chaudhuri2019}. For a Heaviside firing rate, \citet{amari1977} showed that stationary bumps and their stability can be found by tracking the two points where activity crosses threshold (the interfaces), now called the interface method~\citep{coombes2012interface,gokcce2017dynamics,faye2018threshold}. When coupling depends only on the difference between preferred features, a bump at any location is also a solution, so bumps lie on a continuous attractor. This allows arbitrarily precise storage but leaves memory prone to drift, since noise makes bumps wander and heterogeneities that break translation symmetry bias where they settle~\citep{bressloff2001traveling,renart2003,kilpatrick2013wandering,kilpatrick2013optimizing}.

Delays are a natural source of such heterogeneity, and they are not fixed (Fig.~\ref{fig:motivation}C), because myelination depends on the activity of the neurons an axon connects, which changes conduction speeds~\citep{gibson2014,mount2017,fields2015}. Models of this process show that it can self-organize phase-locked oscillations, coordinate spike timing, and regulate network gain~\citep{pajevic2014,noori2020,talidou2022,lefebvre2025}, as reviewed by \citet{nguyen2026}. \citet{coombes2026adaptive} recently incorporated an activity-dependent myelination rule into spiking network models, making delays state dependent and organizing phase-locked patterns. In networks of phase oscillators, adaptive delays can likewise switch the network between collective states~\citep{ruschel2026,jolly2026}.

Here we introduce a neural field model with a fully general delay function $\tau(x,y)$. First, we show that the stationary form of bumps is unaffected by the delay, so the manifold of bump positions remains continuous, but that the dynamics near them are biased. Linearizing Amari's interface equations about a bump gives a linear delay differential system with only four delays, those between the bump edges, and we find that its zero eigenvalue persists while width perturbations drive the position of the bump. A perturbation that initially changes only the width can nevertheless lead the bump to settle at a new location along the continuum attractor. For larger perturbations, a nonlinear edge flow retains the nonlinear evolution equation for the edge positions. Next, we derive the final bump location in closed form, for any delay from the linearization and approximately from an expansion in Fourier modes in the limit of weak heterogeneity, in which the delay is a constant plus a weak dependence on the presynaptic and postsynaptic locations. Finally, we extend a recent model of activity-dependent delays in spiking networks to a neural field, with the delay evolving with the activity of the neurons at its origin. The delay leaves the continuum of bumps unchanged but alters their local stability. Delays that shorten in the active region speed the relaxation of shift perturbations, and those that lengthen reduce the shift displacement a bump retains from a perturbation, suggesting multiple ways delay plasticity could help stabilize bump attractors.
%%%%%%%%%%%%%%%%%%%%%%%%%%%%%
%Models: Describe the basic coupled model
%%%%%%%%%%%%%%%%%%%%%%%%%%%%

\section{The Model}
\label{sec:model}
\begin{figure}[t!]
    \centering
        \includegraphics[width=\textwidth]{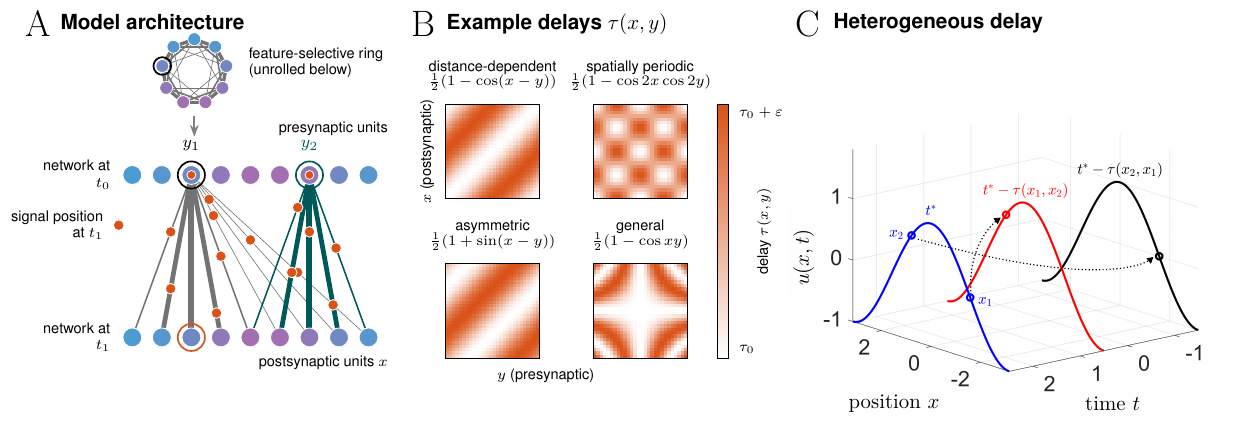}
        \caption{{\bf Model architecture and heterogeneous delays.} {\bf A.} Neural field on a ring of units colored by preferred feature (top), cut open and unrolled into presynaptic units $y$ and postsynaptic units $x$ (pre/postsynaptic copies of the same recurrent layer). Cable thickness shows the coupling strength $w(x-y)$, which is largest for nearby units and weak for distant ones. Signals sent from two presynaptic units $y_1$ and $y_2$ (red dots) at time $t_0$ are at different points along each cable at a later time $t_1$ (orange dots), since the delay $\tau(x,y)$ differs from one connection to the next, including between different units $y$ reaching the same $x$. The two rows show the same network at times $t_0$ and $t_1$, so the connectivity is recurrent, as are the interconnections within the ring. {\bf B.} Examples of spatially heterogeneous delays $\tau(x,y)=\tau+\varepsilon g(x,y)$. Rows index the postsynaptic location $x$ and columns the presynaptic location $y$, and darker shading marks longer delays. The examples are distance-dependent, spatially periodic, asymmetric, and general, the last being the heterogeneity used in our simulations below. {\bf C.} Delayed coupling between two points. A signal from $x_1$ takes longer to reach $x_2$, with delay $\tau(x_2,x_1)$, than a signal from $x_2$ takes to reach $x_1$, with delay $\tau(x_1,x_2)$, because the delay need not be symmetric.}
    \label{fig:schematic}
\end{figure}

Delays in neural circuits arise from the finite speed of axonal propagation and from synaptic transmission, and we include them through a delayed connectivity term. Much previous work, including our own, has assumed a delay that is constant or depends purely on the distance between connecting points~\citep{coombeslaing2009,laing2006,kilpatrick2015delay,parks2026}. Here we let the delay depend on the locations of both neurons. This captures, for instance, transmission times that grow with the distance between them~\citep{jirsahaken1996,atay2004,venkov2007,fayefaugeras2010,veltzfaugeras2011} and, more generally, lets the positions of the neurons, whether in the tissue or in a feature space, enter the model (Fig.~\ref{fig:schematic}A). We consider the equation
\begin{equation}
 \label{neuralfield}
    u_t(x,t) = -u(x,t)
+ \int_{-\pi}^{\pi} w(x-y)f\big(u(y,t-\tau(x,y))\big)\,dy
\end{equation} where $u(x,t)$ represents the synaptic input at $x \in [-\pi,\pi)$ at time $t$; $w(x)$ is a connectivity function that encodes the sign and strength of connections between neurons. We take $w$ to be even and $2\pi$-periodic with a peak at $x=0$ and lateral inhibition, so that neurons close in feature space excite one another while sufficiently distant neurons inhibit one another. The simplest choice with these properties, which we use often, is $w(x)=\cos(x)$. The firing rate function $f$ is a transfer function from synaptic input to firing rate, which is typically monotone, positive, and often saturating, as in the sigmoid $f(u)=1/[1+\exp(-\kappa(u-\theta))]$ with positive gain $\kappa$ and soft threshold $\theta$. For analytical tractability, we take the high-gain limit $\kappa\to\infty$, in which $f$ becomes the Heaviside function $f(u)=H(u-\theta)$, equal to $0$ for $u<\theta$ and $1$ for $u\ge\theta$. A bump is then determined by its two edges, the points where $u$ crosses $\theta$.

The delay $\tau(x,y)$ is the focus of this work, and the way it depends on its two arguments encodes different physical assumptions and different symmetries of the network. Fig.~\ref{fig:schematic}B shows these cases as heat maps with rows $x$, columns $y$, and darker shading for longer delays. A delay that depends only on the difference between locations, $\tau(x,y)=\tau(x-y)$, includes both the constant and the distance-dependent cases (top left). It is constant along the diagonals of the map, so the coupling remains a convolution and a stationary bump can be shifted freely along the ring. If the delay depends only on the presynaptic location, $\tau(x,y)=\tau(y)$, every signal leaving a given unit reaches all of its targets after the same time, as when the delay is set by the length or myelination of the axon. If it depends only on the postsynaptic location, $\tau(x,y)=\tau(x)$, all inputs to a given unit arrive with the same lag, as when dendritic or synaptic processing at the target dominates. Both cases break translation invariance through the dependence on position. Delays that depend on both locations and vary periodically in space (top right) break it similarly while retaining a periodic structure natural on a ring.

Symmetry under exchange of the two locations is distinct from translation invariance. The delay is asymmetric, $\tau(x,y)\neq\tau(y,x)$, when the transmission time from $y$ to $x$ differs from the time to transmit back. An asymmetric delay that depends only on the signed difference, $\tau(x-y)\neq\tau(y-x)$, breaks reflection symmetry but preserves translation invariance (bottom left). A general $\tau(x,y)$ (bottom right) has neither symmetry. Stationary bumps exist for any such delay (Section~\ref{sec:bumps}), and for the stability analysis we take a constant plus a weak heterogeneity (Section~\ref{sec:stability}). Because a bump moves and changes shape in time, a heterogeneous delay means each part of the bump can be driven by a differently lagged copy of the rest (Fig.~\ref{fig:schematic}C). For a Heaviside firing rate, the two edges respond to earlier positions of the edges with different lags, which couples perturbations of the width and position of the bump.

\section{Stationary Bumps}
\label{sec:bumps}
\subsection{Existence of Stationary Bumps}
Following the classic analysis of \citet{amari1977}, we look for input-free, stationary bump solutions $u(x,t) = U(x)$ of model~\eqref{neuralfield}. The form of the bump does not depend on the delay $\tau(x,y)$, and the model reduces to
\begin{equation}
    U(x) =  \int_{-\pi}^{\pi} w(x-y)\,H\!\big(U(y)-\theta\big)\,dy.
\end{equation} If $U(x)$ solves this equation so does $U(x-s)$ for any shift $s$, so stationary bumps form a continuum indexed by their centroid. Thus, we may assume without loss of generality that the bump is centered at $0$ with active region $(-\overline{a},\overline{a})$ for some half-width $\overline{a}>0$. Then $U(x)=\int_{-\overline{a}}^{\overline{a}}w(x-y)dy=W(x+\overline{a})-W(x-\overline{a})$ with $W(x)\equiv\int_0^x w(s)ds$, and self-consistency at the threshold crossing, $U(\overline{a})=\theta$, gives $\theta=W(2\overline{a})$ since $W$ is odd. For $w(x)=\cos(x)$, this yields the half-widths $\overline{a}=\tfrac{1}{2}\arcsin(\theta)$ and $\overline{a}=\tfrac{\pi}{2}-\tfrac{1}{2}\arcsin(\theta)$ with profile $U(x)=2\sin(\overline{a})\cos(x)$. These exist for $0<\theta<1$ and correspond to a narrow and a wide bump~\citep{amari1977,coombesowen2004,coombes2012interface}. Since the width mode is stable only when $w(2\overline{a})<0$ (Section~\ref{sec:stability}), we focus on the wide bump. While the form of the bump does not depend on the delay~\citep{fayefaugeras2010,veltzfaugeras2011}, its stability and local dynamics do, as we now describe.

\subsection{Stability of Stationary Bumps}
\label{sec:stability}
\begin{figure}[t!]
    \centering
        \includegraphics[width=\textwidth]{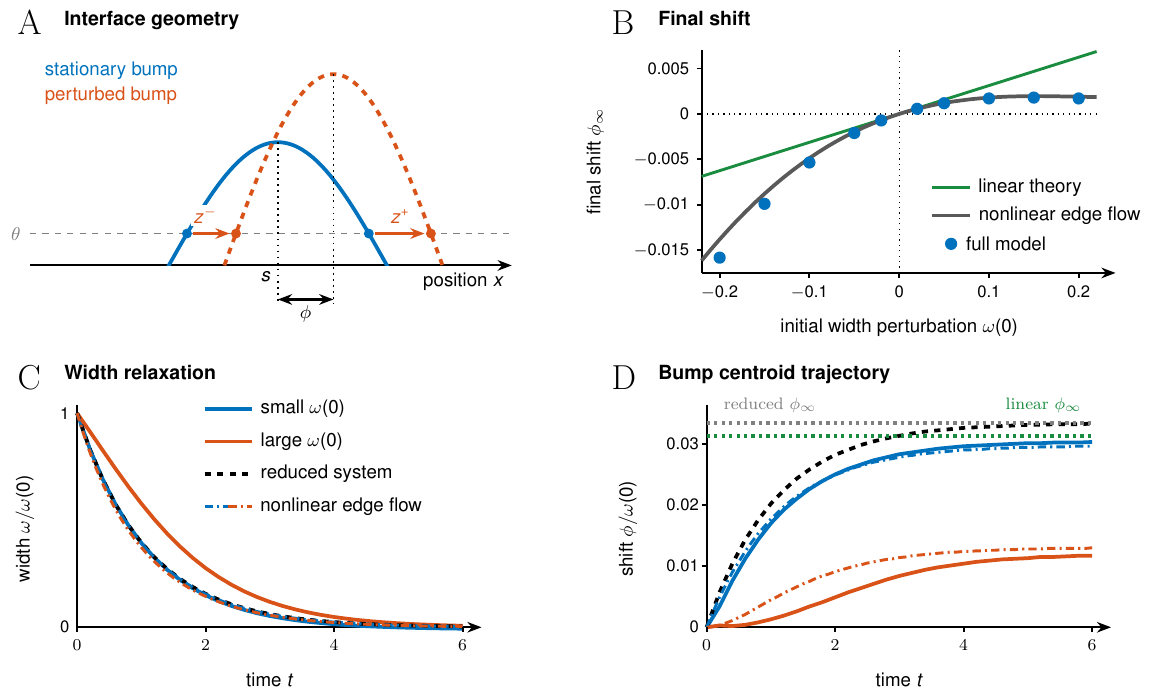}
        \caption{{\bf Interface geometry and drift dynamics.} {\bf A.} A stationary bump (solid) and a perturbed bump (dashed) have threshold crossings $a^\pm(t)=\overline{a}_\pm+z^\pm(t)$ around the stationary edges $\overline{a}_\pm=s\pm\overline{a}$, which decompose into a shift $\phi=(z^++z^-)/2$ and a width change $\omega=(z^+-z^-)/2$. {\bf B.} Final shift against the initial width perturbation in the full model (points), Eq.~\eqref{exactshift} (green) and the nonlinear edge flow (gray). {\bf C, D.} Width relaxation and position drift for a small ($\omega(0)=0.01$, blue) and a large ($\omega(0)=0.15$, orange) perturbation, normalized by $\omega(0)$, in the full model (solid), the reduced system of Eq.~\eqref{phi_omega_sys} (black dashed) and the nonlinear edge flow of Section~\ref{sec:edgeflow} (dash-dot). Dotted lines in D mark the final shift of the reduced system, Eq.~\eqref{amari_ss} (gray), and of Eq.~\eqref{exactshift} (green). Parameters are $\theta=0.5$, $\varepsilon=0.3$, $\tau=0$, $\kappa=40$, $g(x,y)=1-\cos(xy)$ and $s=1$.}
    \label{fig:interface}
\end{figure}

To investigate the stability of the stationary bumps, we use Amari's interface method~\citep{amari1977,coombesowen2004,coombes2012interface}, which tracks the two points $a^\pm(t)$ at which the activity crosses threshold (Fig.~\ref{fig:interface}A), defined so that $u(a^\pm(t),t)=\theta$. Differentiating this condition gives the exact edge equation
\begin{equation} \label{amari}
    \frac{da^{\pm} (t)}{dt} = -\frac{\frac{\partial}{\partial t}u(a^{\pm}(t),t)}{\frac{\partial}{\partial x}u(a^{\pm} (t),t)},
\end{equation} where, by model~\eqref{neuralfield}, the numerator is $-\theta$ plus the delayed input $\int_{-\pi}^{\pi}w(a^\pm(t)-y)H\big(u(y,t-\tau(a^\pm(t),y))-\theta\big)dy$. For a heterogeneous delay, the set of locations $y$ whose delayed activity exceeds threshold depends on the histories of both edges through an implicit relation, and the slope in the denominator depends on the whole profile. There are at least two ways of closing Eq.~\eqref{amari}, which we describe here. Linearizing about the stationary edges keeps the delays exactly and leaves a delay differential system with only four delays between the edges. A nonlinear edge flow, for larger perturbations, keeps the edge positions nonlinear but expands each delayed edge to first order in its delay (Section~\ref{sec:edgeflow}).

To linearize, let $\overline{a}_\pm=s\pm\overline{a}$ be the stationary edges and write $a^\pm(t)=\overline{a}_\pm+z^\pm(t)$ with $z^\pm$ small. The numerator of Eq.~\eqref{amari} vanishes for the stationary bump, so it is first order in $z$, and the slope can be replaced by its stationary value $\gamma^{-1}\equiv|U'(\pm\overline{a})|=w(0)-w(2\overline{a})$ with a second-order error. For a small perturbation the active set is a single interval $(y_-,y_+)$, because the stationary bump crosses threshold transversally, so the delayed input to edge $i$ is $I^i=W(a^i-y_-)-W(a^i-y_+)$. The endpoints solve $y_j=a^j\big(t-\tau(a^i(t),y_j)\big)$, which we write as $y_j=\overline{a}_j+\eta_j$ with $\eta_j=z^j(t-\tau_{ij}-\delta)$, where $\tau_{ij}=\tau(\overline{a}_i,\overline{a}_j)$ is the delay from edge $j$ to edge $i$ and $\delta$ is the change in that delay from displacing the edges. For a continuous $\tau$ with bounded slope, $\delta$ is first order and multiplies the first-order edge velocity $\dot z^j$, so $\eta_j=z^j(t-\tau_{ij})+O(z^2)$ and the heterogeneity enters only through the four values $\tau_{ij}$. Expanding $I^i$ about the stationary edges, with $W'=w$ and $w$ even, gives $I^i=\theta+w(\overline{a}_i-\overline{a}_-)\big[z^i-\eta_-\big]-w(\overline{a}_i-\overline{a}_+)\big[z^i-\eta_+\big]+O(z^2)$, and inserting this into $dz^\pm/dt=\pm\gamma(I^\pm-\theta)$ yields
\begin{align}
\begin{split} \label{zsystem}
    \frac{dz^{+}}{dt} &= \gamma\Big[(w_2-w_0)\,z^+(t)+w_0\,z^+(t-\tau_{++})-w_2\,z^-(t-\tau_{+-})\Big],\\
    \frac{dz^{-}}{dt} &= \gamma\Big[(w_2-w_0)\,z^-(t)+w_0\,z^-(t-\tau_{--})-w_2\,z^+(t-\tau_{-+})\Big],
\end{split}
\end{align}
with $w_0=w(0)$, $w_2=w(2\overline{a})$, and $\gamma^{-1}=w_0-w_2$. The heterogeneous delay $\tau(x,y)$ influences Eq.~\eqref{zsystem}, and thus the local stability, only through the present and delayed positions of the edges. Assuming $\mathbf{z}(t)=e^{\lambda t}\mathbf{z}_0$, the Evans function is
\begin{equation}
    \label{evans} E(\lambda)=\Big[\lambda-\gamma(w_2-w_0)-\gamma w_0e^{-\lambda\tau_{++}}\Big]\Big[\lambda-\gamma(w_2-w_0)-\gamma w_0e^{-\lambda\tau_{--}}\Big]-\gamma^2w_2^2\,e^{-\lambda(\tau_{+-}+\tau_{-+})}.
\end{equation} The value $\lambda=0$ is a root of $E(\lambda)$ for any delays and any bump location $s$, with eigenvector $z^+=z^-$, since the delays are irrelevant at $\lambda=0$. It is illustrative to change variables to $\phi=\frac{1}{2}(z^++z^-)$ and $\omega=\frac{1}{2}(z^+-z^-)$, the perturbations of the position and width of the bump (Fig.~\ref{fig:interface}A). The zero eigenvalue then corresponds to the pure shift $(\phi,\omega)=(1,0)$, so the continuum of bumps remains neutrally stable to shifts however heterogeneous the delay is.

The delay does determine where along the continuous attractor the bump settles after a width perturbation. Summing the two equations of Eq.~\eqref{zsystem} and using $\phi=\frac{1}{2}(z^++z^-)$ gives
\begin{equation*}
    2\dot\phi=\gamma w_0\big[z^+(t-\tau_{++})-z^+(t)+z^-(t-\tau_{--})-z^-(t)\big]-\gamma w_2\big[z^-(t-\tau_{+-})-z^-(t)+z^+(t-\tau_{-+})-z^+(t)\big].
\end{equation*}
Every term is a delayed value minus the current value, so $\phi$ changes only because the edges were elsewhere in the past, and not at all without delays. Suppose the bump is perturbed in width only, $z^\pm(t)=\pm\omega_*$ for $t\in[-\tau_{\max},0]$ with $\tau_{\max}=\max_{ij}\tau_{ij}$, and that all other roots of $E$ have negative real part. The bump then relaxes to a shifted copy of itself. Integrating over $t>0$, with $z^\pm\to\phi_\infty$ and $\omega\to0$, each bracket becomes $\int_{-\tau}^{0}z\,ds-\tau\phi_\infty$, the area of the history over one delay minus the delay times the final value. For the width perturbation above these areas are $\pm\tau_{ij}\omega_*$ and $\phi(0)=0$, which gives
\begin{equation*}
    2\phi_\infty=\gamma\omega_*\big[w_0(\tau_{++}-\tau_{--})+w_2(\tau_{+-}-\tau_{-+})\big]-\gamma\phi_\infty\big[w_0(\tau_{++}+\tau_{--})-w_2(\tau_{+-}+\tau_{-+})\big],
\end{equation*}
and solving for $\phi_\infty$ gives the position of the shifted bump,
\begin{equation} \label{exactshift}
    \phi_\infty=\frac{\omega_*\gamma\big[w_0(\tau_{++}-\tau_{--})+w_2(\tau_{+-}-\tau_{-+})\big]}{2+\gamma\big[w_0(\tau_{++}+\tau_{--})-w_2(\tau_{+-}+\tau_{-+})\big]}.
\end{equation}
For a general history only the numerator changes, so the denominator does not depend on the history.

In simulations the final shift follows Eq.~\eqref{exactshift} for small width perturbations (Fig.~\ref{fig:interface}B), the width perturbation decays (Fig.~\ref{fig:interface}C), and the bump centroid drifts to this position (Fig.~\ref{fig:interface}D). The resulting shift is set by how differently the two edges are delayed. It vanishes when $\tau_{++}=\tau_{--}$ and $\tau_{+-}=\tau_{-+}$, which includes every symmetric, translation invariant delay. For a delay that depends only on the presynaptic location, $\tau(x,y)=\tau_{\mathrm{pre}}(y)$, Eq.~\eqref{exactshift} reduces to
\begin{equation*}
    \phi_\infty=\frac{\omega_*\big[\tau_{\mathrm{pre}}(s+\overline{a})-\tau_{\mathrm{pre}}(s-\overline{a})\big]}{2+\tau_{\mathrm{pre}}(s+\overline{a})+\tau_{\mathrm{pre}}(s-\overline{a})}.
\end{equation*}

\begin{figure}[t!]
    \centering
        \includegraphics[width=\textwidth]{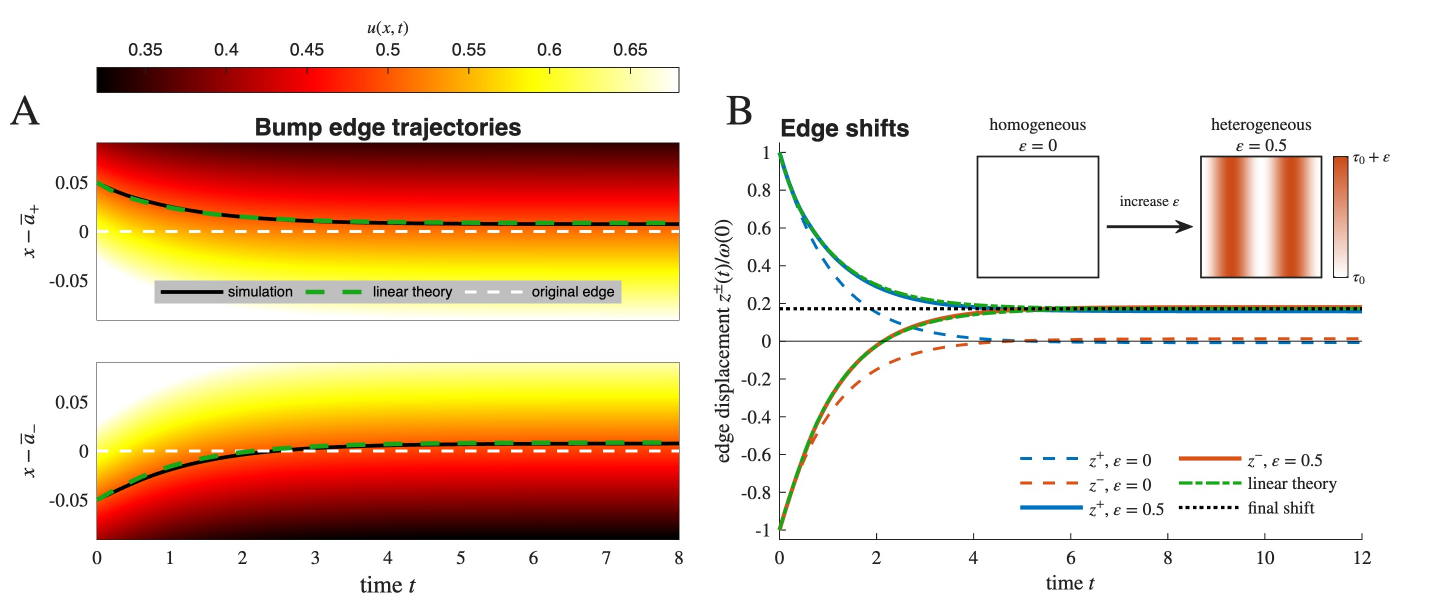}
        \vspace{-2mm}
        \caption{{\bf A width perturbation leaves the bump at a new position.} Full-model simulation of a bump with an initial expansion. {\bf A.} Activity $u(x,t)$ near the right and left edges of the bump, with the interior and exterior of the bump cut out, for $\varepsilon=0.5$ and $\omega(0)=0.05$. The edge where $u=\theta$ (black) relaxes from its expanded position and settles to the right of its original position (white dashed), following the linear theory of Eq.~\eqref{zsystem} (green dashed). {\bf B.} Edge displacements $z^\pm(t)/\omega(0)$ from the stationary edges for $\varepsilon=0$ (dashed) and $\varepsilon=0.5$ (solid), with $\omega(0)=0.01$. Insets show the delay $\tau(x,y)$ in each case, with rows indexing $x$ and columns $y$. For $\varepsilon=0.5$ both edges settle at the same nonzero displacement, in close agreement with the linear theory (green dash-dot) and its final shift, Eq.~\eqref{exactshift} (dotted). For $\varepsilon=0$ both edges return to zero. The delay is the presynaptic $g(y)=1-\cos 2y$ with $\tau=0$, the bump is centered at $s=1$, and other parameters are $\theta=0.5$ and $\kappa=40$.}
    \label{fig:spacetime}
    \vspace{-4mm}
\end{figure}

\begin{figure}[t!]
    \centering
        \includegraphics[width=\textwidth]{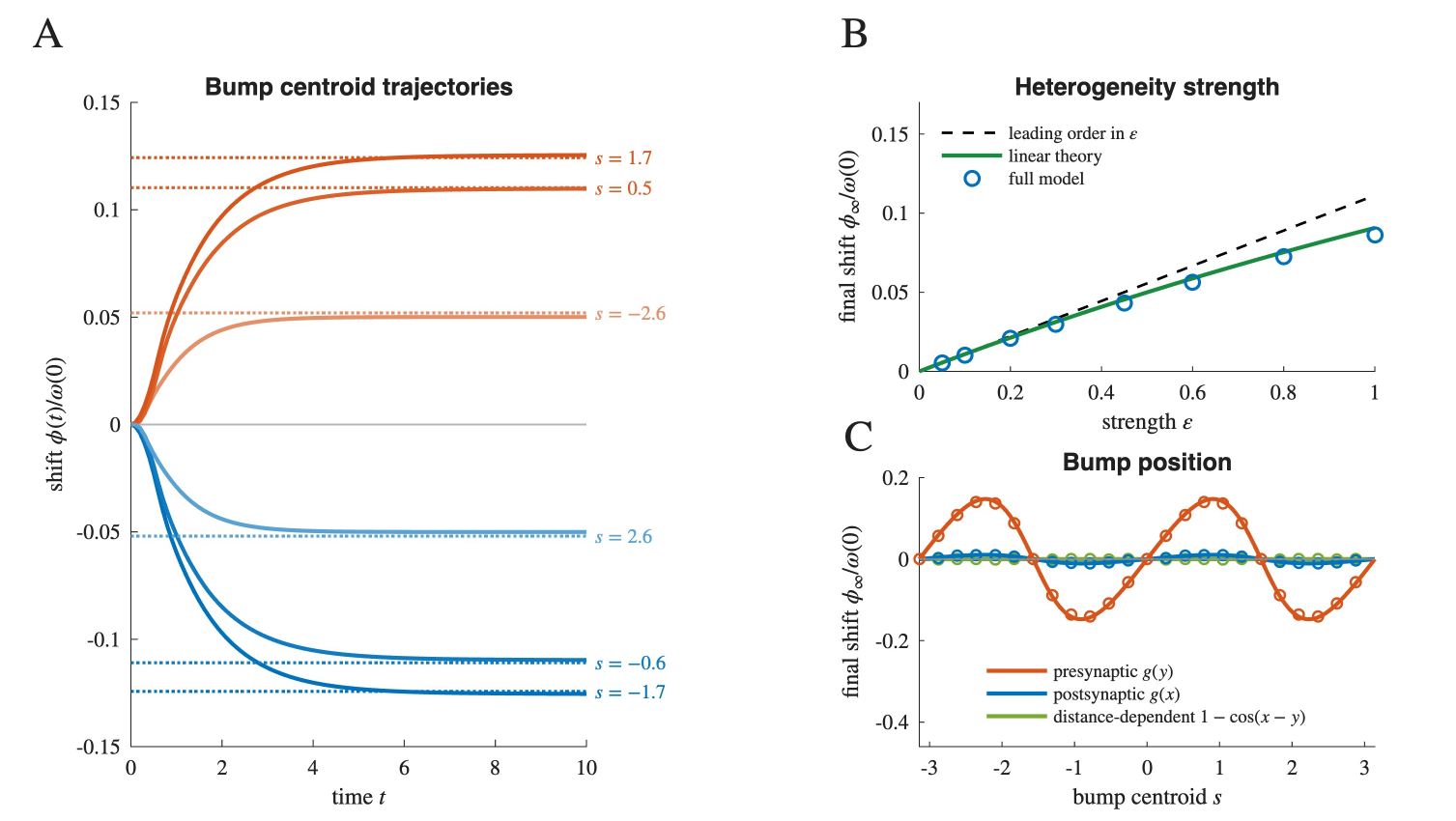}
        \vspace{-2mm}
        \caption{{\bf Final shift after a width perturbation.} All panels show the shift per unit initial width perturbation, from full-model simulations against Eq.~\eqref{exactshift}. {\bf A.} Bump centroid over time for six initial positions $s$ (solid), with the final shift of Eq.~\eqref{exactshift} (dotted). {\bf B.} Final shift against the heterogeneity strength $\varepsilon$ at $s=1$ for the full model (circles), the linear theory of Eq.~\eqref{exactshift} (green) and the leading-order result of Eq.~\eqref{driftlead} (dashed). {\bf C.} Final shift against $s$ for presynaptic (orange), postsynaptic (blue) and distance-dependent (green) delays, for the full model (circles) and Eq.~\eqref{exactshift} (curves). The distance-dependent delay is translation invariant and symmetric, so it gives no shift at any $s$, and the postsynaptic shift is small. The parameters are $\theta=0.5$, $\kappa=40$ and $\tau=0$, with $g(x,y)=1-\cos(xy)$ and $\varepsilon=0.3$ in A, $g(x,y)=1-\cos(xy)$ in B, and $\varepsilon=0.4$ in C with presynaptic $\varepsilon g(y)$, postsynaptic $\varepsilon g(x)$, $g(u)=1-\cos 2u$, and distance-dependent $\varepsilon[1-\cos(x-y)]$.}
    \label{fig:exactshift}
    \vspace{-4mm}
\end{figure}

Fig.~\ref{fig:spacetime} shows this in a simulation of the full model. After a width perturbation the two edges relax toward the stationary width (Fig.~\ref{fig:spacetime}A), but with a heterogeneous delay they do not return to their starting positions. Both edges end at the same displaced position, so the bump has moved along the continuum, whereas in the control with $\varepsilon=0$ they return to zero (Fig.~\ref{fig:spacetime}B). In simulations of the full neural field model the shift develops over the relaxation time of the width and settles on the value of Eq.~\eqref{exactshift} from every starting position (Fig.~\ref{fig:exactshift}A). Eq.~\eqref{exactshift} is also exact for simulations of the linear system, Eq.~\eqref{zsystem}. The shift grows linearly with the heterogeneity strength at weak heterogeneity, but this linear growth overestimates it once $\varepsilon$ is no longer small (Fig.~\ref{fig:exactshift}B).

For a delay that depends only on the postsynaptic location, $\tau(x,y)=\tau_{\mathrm{post}}(x)$, Eq.~\eqref{exactshift} gives
\begin{equation*}
    \phi_\infty=\frac{\omega_*\gamma(w_0+w_2)\big[\tau_{\mathrm{post}}(s+\overline{a})-\tau_{\mathrm{post}}(s-\overline{a})\big]}{2+\tau_{\mathrm{post}}(s+\overline{a})+\tau_{\mathrm{post}}(s-\overline{a})},
\end{equation*}
which is the presynaptic result multiplied by $\gamma(w_0+w_2)$. This factor is small for the wide bump, so presynaptic heterogeneity breaks the translation symmetry of the local stability much more strongly than postsynaptic heterogeneity, biasing where along the continuous attractor the bump settles (Fig.~\ref{fig:exactshift}C). The intuition for why presynaptic heterogeneity has the stronger shifting effect is that each edge is driven by a balance of excitation from itself and inhibition from the opposite edge. Postsynaptic heterogeneity in the delays results in each edge receiving its excitatory and inhibitory input at the same time, largely preserving the balance, whereas a presynaptic delay lags the excitatory and inhibitory inputs differently, since they originate at different edges. This mismatch in the timing of excitation and inhibition pushes each edge off its stationary position while the width relaxes, and the net push moves the bump.

\subsection{Nonlinear Edge Flow}
\label{sec:edgeflow}
Eq.~\eqref{exactshift} is accurate only for small width perturbations (Fig.~\ref{fig:interface}B). As an alternative to the linearization in Eq.~\eqref{zsystem}, which keeps the delays exact but is valid only for small perturbations, we can instead keep the edge positions nonlinear and approximate only the delays, expanding each to first order. Take $w(x)=\cos x$ and write $a^\pm(t)=s(t)\pm h(t)$ for the centroid and half-width of the active set, which are $s+\phi$ and $\overline{a}+\omega$ in the notation of Section~\ref{sec:stability}, with the delays $\tau_{ij}$ now evaluated at these edges. Evaluating the delayed input of model~\eqref{neuralfield} at the edges gives the numerators of Eq.~\eqref{amari},
\begin{align*}
    u_t(a^+,t)&=-\theta+\sin\!\big(a^+-a^-(t-\tau_{+-})\big)-\sin\!\big(a^+-a^+(t-\tau_{++})\big),\\
    u_t(a^-,t)&=-\theta+\sin\!\big(a^--a^-(t-\tau_{--})\big)-\sin\!\big(a^--a^+(t-\tau_{-+})\big).
\end{align*}
We close Eq.~\eqref{amari} by using the slope of a stationary bump with the current half-width $h(t)$, so that $\gamma^{-1}(t)=1-\cos 2h(t)$ varies in time, and by expanding each delayed edge to first order in its delay, $a^j(t-\tau_{ij})\approx a^j-\tau_{ij}\dot a^j$. The slope is an approximation for the perturbed profile and not an expansion in the perturbation. The edge condition $u_t+u_x\dot a^\pm=0$ then becomes a linear system for the edge velocities,
\begin{equation}\label{strongflow}
    \begin{pmatrix}1+\gamma\tau_{++} & -\gamma\cos(2h)\,\tau_{+-}\\ -\gamma\cos(2h)\,\tau_{-+} & 1+\gamma\tau_{--}\end{pmatrix}
    \begin{pmatrix}\dot a^+\\ \dot a^-\end{pmatrix}
    =\gamma\big(\sin 2h-\theta\big)\begin{pmatrix}1\\-1\end{pmatrix},
\end{equation}
with $\dot s=\frac{1}{2}(\dot a^++\dot a^-)$ and $\dot h=\frac{1}{2}(\dot a^+-\dot a^-)$. The right-hand side vanishes when $\sin 2h=\theta$, that is $h=\overline{a}$, so every such state is a fixed point for any $s$, which is the continuum of stationary bumps. For $\tau_{+-}=\tau_{-+}$ the center and half-width obey
\begin{align*}
    \dot s&=\frac{\gamma^2(\sin 2h-\theta)(\tau_{--}-\tau_{++})}{2\Delta},\\
    \dot h&=\frac{\gamma(\sin 2h-\theta)\big[1+\frac{1}{2}\gamma(\tau_{++}+\tau_{--})-\gamma\cos(2h)\,\tau_{+-}\big]}{\Delta},
\end{align*}
with $\Delta=(1+\gamma\tau_{++})(1+\gamma\tau_{--})-\gamma^2\cos^2(2h)\,\tau_{+-}^2$. The center drifts only through the difference $\tau_{--}-\tau_{++}$ between the delays each edge receives from itself, as in Eq.~\eqref{exactshift}, whereas the half-width involves only the sum $\tau_{++}+\tau_{--}$. Integrating the flow from an initial state gives the position where the bump settles.

For the delay of Fig.~\ref{fig:interface} the flow follows the full model for the width relaxation, the drift and the final shift (Fig.~\ref{fig:interface}B--D), including the asymmetry between contractions and expansions that Eq.~\eqref{exactshift} misses. It remains accurate for longer delays, up to several times the relaxation time of the width, except for large expansions, which it overestimates and, at the longest delays, fails to capture.

\subsection{Weak Heterogeneity}
To obtain simple expressions and to connect with the Fourier analysis below, we apply perturbation theory to a hard delay with a weak heterogeneity, $\tau(x,y)=\tau+\varepsilon g(x,y),$ so that the model becomes
\begin{align}
\begin{split} \label{perturbative_delay}
    u_t(x,t) = -u(x,t)
&+ \int_{-\pi}^{\pi} w(x-y)\,H\!\big(u(y,t-\tau-\varepsilon g(x,y))-\theta\big)\,dy
\end{split}
\end{align} where $\varepsilon \ll 1$ and $g(x,y)$ is non-negative and continuous with a bounded slope and periodic on the ring, $g(-\pi,y)=g(\pi,y)$ and $g(x,-\pi)=g(x,\pi)$. This form includes each of the cases discussed in Section~\ref{sec:model} through the choice of $g$. The translation invariant problem is recovered when $\varepsilon=0$ or when $g$ depends only on $x-y$. The edge delays become $\tau_{ij}=\tau+\varepsilon g_{ij}$, where $g_1=g(s+\overline{a},s+\overline{a})$, $g_2=g(s+\overline{a},s-\overline{a})$, $g_3=g(s-\overline{a},s+\overline{a})$, and $g_4=g(s-\overline{a},s-\overline{a})$ are the values of $g$ at the corners of the square with vertices $(s\pm\overline{a},s\pm\overline{a})$. We combine them as $G_\pm=w_0(g_1\pm g_4)+w_2(g_2\pm g_3)$. Expanding Eq.~\eqref{exactshift} to leading order in $\varepsilon$ gives
\begin{equation} \label{driftlead}
    \phi_\infty \approx \frac{\varepsilon\,\omega_*\gamma G_-}{2(1+\tau)}.
\end{equation}
Evaluating Eq.~\eqref{amari} at the delayed time gives
\begin{equation}\label{tau_interface}
    \frac{da^\pm(t-\tau)}{dt} \approx \pm \gamma u_t(a^\pm(t-\tau),t-\tau),
\end{equation} which we use in Section~\ref{sec:fourier}. Because the right-hand side involves the derivative at the delayed time, the reduced equations there are neutral delay differential equations. This form comes from expanding in $\varepsilon$, not from the model itself, whose delays enter only through the state (Section~\ref{sec:stability}).

A reduced system for the position and width follows from expanding the delays in $\varepsilon$ as well. Taking $\tau=0$ and expanding $z^j(t-\varepsilon g_{ij})\approx z^j(t)-\varepsilon g_{ij}\,\frac{dz^j}{dt}$ in Eq.~\eqref{zsystem}, and keeping terms of first order in $\varepsilon$, we arrive at the system
\begin{align}
    \begin{split}  \label{phi_omega_sys}
        &\phi'(t) = -\varepsilon \gamma^2 w_2 G_-\,\omega(t)\\
        &\omega'(t) = \gamma w_2\big(2-\varepsilon\gamma G_+\big)\omega(t).
    \end{split}
\end{align}
For $\tau>0$ the same expansion produces a delayed derivative $z'(t-\tau)$. This term is an artifact of expanding the delay in $\varepsilon$, and the linearized system, Eq.~\eqref{zsystem}, does not have it.

The translation mode remains an exact zero eigenvalue, as in Eq.~\eqref{zsystem}, so a pure shift ($\omega=0$) produces no drift. The heterogeneity moves the bump only through its width. The width obeys its own equation and relaxes at an $O(1)$ rate, since $w(2a)<0$ for cosine connectivity, and drives the position through an $O(\varepsilon)$ coupling, so the position moves while the width relaxes and then stops. A width perturbation thus carries the bump to a new point on the continuum. The displacement is proportional to a weighted average of the differences of $g$ at the corners of the square $(s\pm a,s\pm a)$, which for small $\overline{a}$ reduces to $2\overline{a}\big[(w_0-w_2)\,\partial_y g+(w_0+w_2)\,\partial_x g\big]$ at $(s,s)$. The first derivatives of $g$ at the centroid of the bump thus set the drift, and the presynaptic derivative dominates for the wide bump.

Assuming the history functions $\phi(t)\equiv 0$ and $\omega(t)\equiv \varepsilon\omega_0$ on $[-\tau_{\text{max}},0],$ integrating Eq.~\eqref{phi_omega_sys} gives the final position $\phi_{\infty} = \lim\limits_{t\rightarrow \infty}\phi(t)$ as
\begin{equation} \label{amari_ss}
    \phi_\infty = \frac{\varepsilon^2\gamma\omega_0G_-}{2-\varepsilon\gamma G_+}.
\end{equation}
Eq.~\eqref{amari_ss} agrees with Eq.~\eqref{driftlead} at leading order and with Eq.~\eqref{exactshift} up to a relative error of order $\varepsilon$ from the denominator. Eq.~\eqref{driftlead} expands Eq.~\eqref{exactshift} in $\varepsilon$, whereas Eq.~\eqref{amari_ss} solves the system obtained by Taylor-expanding the delayed terms before integrating, which is consistent only to first order. From Eq.~\eqref{phi_omega_sys}, the nonzero eigenvalue is $\gamma w_2\big(2-\varepsilon\gamma G_+\big)$, compared with $2\gamma w_2<0$ without delay. Since $G_+$ is a weighted sum of $g$ at the corners of the square $(s\pm\overline{a},s\pm\overline{a})$, the relaxation rate of width perturbations depends on position, unlike in the non-delayed model. The reduced system applies only while $\varepsilon\gamma G_+<2$, so that the width still relaxes. For a presynaptic delay, $g=g(y)$, we have $G_-=\gamma^{-1}\big[g(s+\overline{a})-g(s-\overline{a})\big]$ and Eq.~\eqref{amari_ss} reduces to $\tfrac{1}{2}\varepsilon^2\omega_0\big[g(s+\overline{a})-g(s-\overline{a})\big]$ at leading order. For a postsynaptic delay, $g=g(x)$, we have $G_-=(w_0+w_2)\big[g(s+\overline{a})-g(s-\overline{a})\big]$, which contains the small factor $\gamma(w_0+w_2)$ from Section~\ref{sec:stability}.

\begin{figure}[t!]
    \centering
        \includegraphics[width=0.85\textwidth]{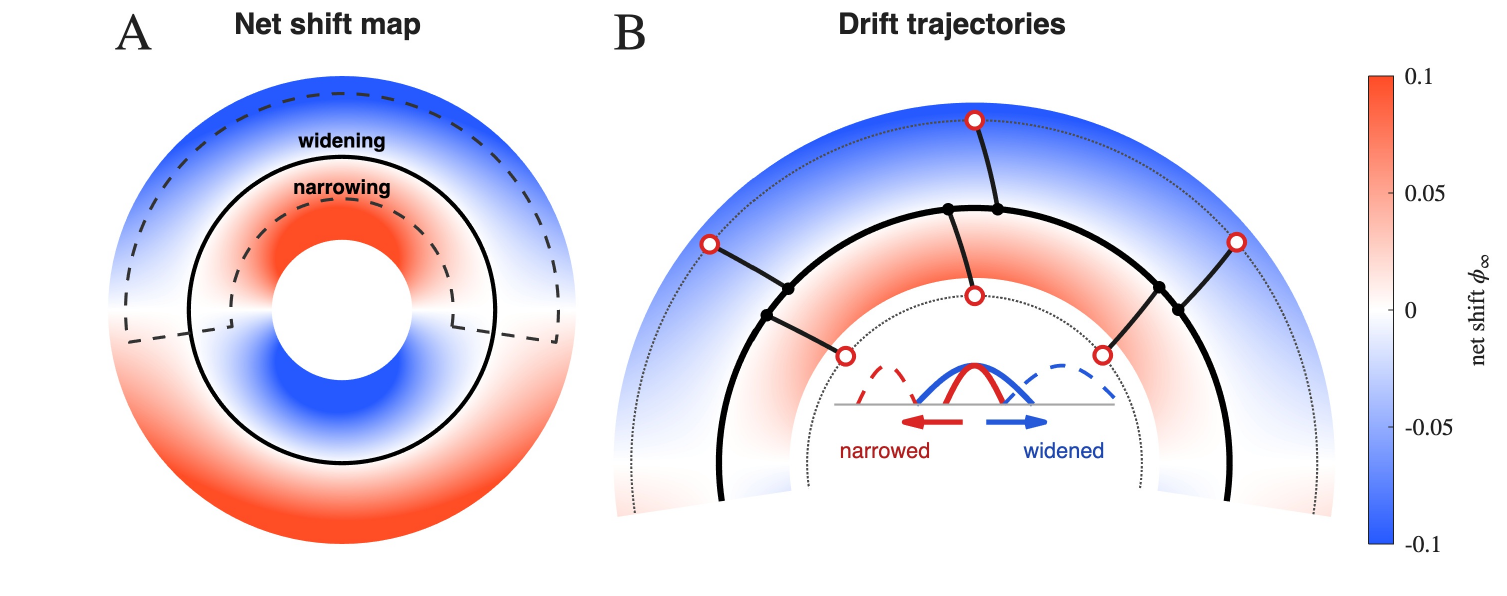}
        \vspace{-2mm}
        \caption{{\bf Width perturbations displace the bump along the ring of stationary bumps.} {\bf A.} Net shift $\phi_\infty=s_\infty-s_0$ against the initial centroid $s_0$ (angle) and half-width $h$ (radius). The black circle $h=\overline{a}$ marks the stationary bumps, with narrowing perturbations inside and widening perturbations outside. The dashed outline is magnified in B. {\bf B.} Section between the two sign changes of the shift, with six trajectories from open circles (initial states) to dots (final positions) and dotted arcs at the initial radii. The cartoon shows a widened and a narrowed bump that start at the same position and drift in opposite directions (dashed, final profile). The delay is $\tau(x,y)=\tau_0[1+\rho(\cos x+\cos y)/2]$ with $\tau_0=0.8$, $\rho=0.9$ and $\theta=0.5$.}
    \label{fig:plane}
    \vspace{-4mm}
\end{figure}

Fig.~\ref{fig:plane} shows the same effect at strong heterogeneity, where the displacements are large enough to see. It integrates the nonlinear edge flow of Eq.~\eqref{strongflow}. Panel A maps the net shift of a bump onto the ring, with the bump centroid as the angle and the half-width $h$ as the radius. The circle $h=\overline{a}$ is the continuum of stationary bumps. A widened bump drifts one way and a narrowed bump drifts the other, and the direction reverses with the bump centroid, in line with the sign changes of Eq.~\eqref{exactshift}. Panel B zooms in on the section of the ring between the two positions where the shift changes sign. Six trajectories start from an expansion and a contraction of the same size at three positions. Each relaxes onto the circle and ends displaced along it, with expansions drifting toward $s=0$ and contractions toward $s=\pi$, so the stationary bumps remain a continuum and no position becomes an isolated attractor.

\section{Fourier Reduction for Weak Heterogeneity}
\label{sec:fourier}
The interface analysis of Section~\ref{sec:stability} tracks only the two edges of the bump. For a weak heterogeneity we can also follow the whole activity profile by expanding it in Fourier modes. For cosine connectivity, whose only nonzero Fourier modes are $n=\pm1$, this shows that every mode except the first decays, so the solution relaxes to a shifted cosine bump, and it gives a second formula for the final position of the bump, which we compare with the interface results of Section~\ref{sec:stability}.

\begin{figure}[t!]
    \centering
        \includegraphics[width=\textwidth]{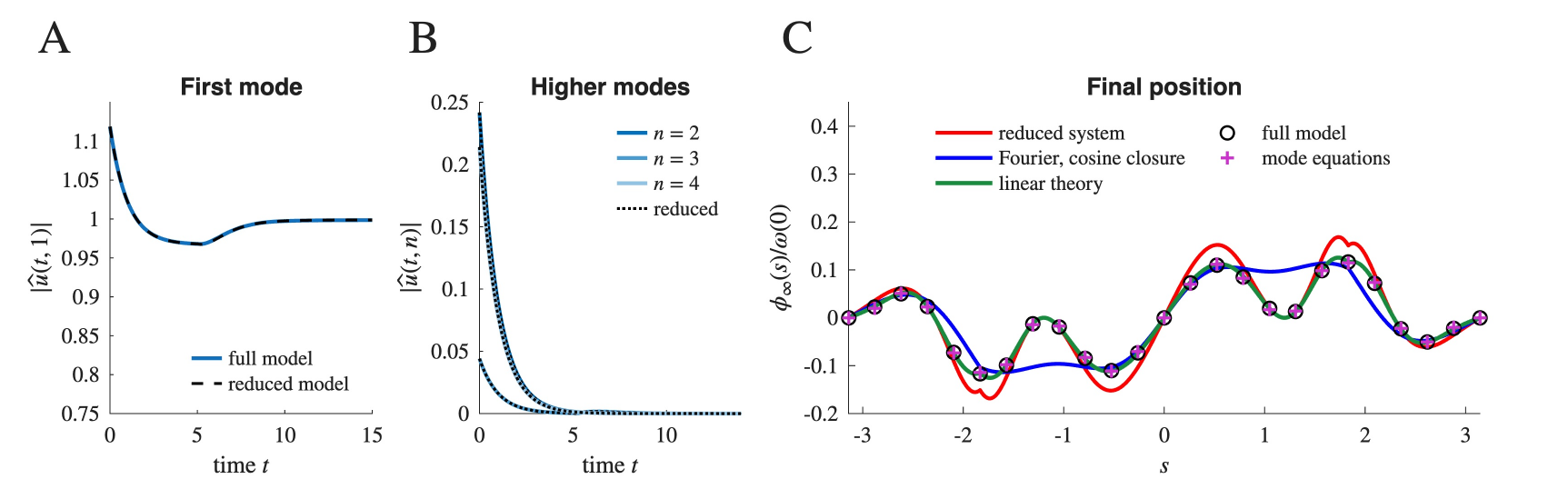}
        \caption{{\bf Fourier reduction compared with the full model.} {\bf A.} Modulus $|\hat{u}(t,1)|$ of the first mode in a full-model simulation (solid) and in the reduced model of Eq.~\eqref{fourier1} (dashed). It is the only mode that does not decay, and the change in slope at $t=\tau$ marks the arrival of the delayed feedback. {\bf B.} Moduli $|\hat{u}(t,n)|$ of the higher modes, which decay as the solution approaches a shifted cosine bump, in agreement with Eqs.~\eqref{fourier1} and~\eqref{fouriern} (dotted). {\bf C.} Final position $\phi_\infty$ per unit initial width perturbation $\omega(0)$ against the initial bump position $s$, for the reduced-system formula, Eq.~\eqref{amari_ss} (red), the cosine closure, Eq.~\eqref{fourier_ss} (blue), the linear theory, Eq.~\eqref{exactshift} (green), the mode equations (crosses), and the full model (circles). The linear theory and the mode equations follow the full model, the reduced-system formula overshoots the extrema, and the cosine closure neglects the higher modes forced by the dependence of $g$ on $x$. Small kinks near $s\approx\pm1.8$ occur where a bump edge crosses $x=\pm\pi$, at which $g$ has a kink. In {\bf A} and {\bf B} the initial condition is $2\cos(x)+\cos(\cosh(x))$ for $t\le0$, the delay is $\tau(x,y)=5+0.1[2-\cos(2(x-y))]$, $\theta=0.1$, and the full model has a steep sigmoid firing rate. In {\bf C}, $g(x,y)=1-\cos(xy)$, $\varepsilon=0.3$, $\tau=0$, $\theta=0.5$, and $\kappa=40$.}
    \label{fig:fourier_coeff}
\end{figure}

Returning to Eq.~\eqref{perturbative_delay}, we Taylor expand the delay heterogeneity to first order in $\varepsilon$, which brings in delta functions at the delayed edges $a^\pm_\tau$, where a subscript $\tau$ denotes evaluation at the delay $\tau$. Combining this with Eq.~\eqref{tau_interface} gives
\begin{equation}
    u_t(x,t) = -u(x,t)+\int_{a^-_\tau}^{a^+_\tau}w(x-y)dy-\varepsilon\bigg[w(x-a^+_\tau)g(x,a^+_\tau)\frac{da^+_\tau}{dt}-w(x-a^-_\tau)g(x,a^-_\tau)\frac{da^-_\tau}{dt}\bigg].
\end{equation}
To obtain evolution equations for the Fourier modes of $u$, we first define the $n$th Fourier coefficient of $g$ in $x$, $\hat{g}(t,n;y)=\frac{1}{2\pi}\int_{-\pi}^\pi g(x,t;y)e^{-inx}dx$. Specifying $w(x) = \cos(x)$ and writing the bump position and half-width as $s(t)$ and $h(t)$ as in Section~\ref{sec:edgeflow}, we find that the integral of $w$ over the active interval is $2\sin(h)\cos(x-s)$, which drives only the first mode. Defining
\begin{equation*}
    Q^\pm_n(t) = \hat{g}(t,n-1;a^\pm_\tau)e^{-ia^\pm_\tau}+\hat{g}(t,n+1;a^\pm_\tau)e^{ia^\pm_\tau},
\end{equation*}
the first mode obeys
\begin{equation} \label{fourier1}
    \hat{u}'(t,1) = -\hat{u}(t,1) + \sin(h_\tau)e^{-is_\tau}-\frac{1}{2}\varepsilon\Big[Q^+_1\frac{da^+_\tau}{dt}-Q^-_1\frac{da^-_\tau}{dt}\Big],
\end{equation} with the $n=-1$ mode satisfying the complex conjugate equation, and for $n\neq \pm 1$ the evolution equation is
\begin{equation} \label{fouriern}
    \hat{u}'(t,n) = -\hat{u}(t,n)-\frac{1}{2}\varepsilon\Big[Q^+_n\frac{da^+_\tau}{dt}-Q^-_n\frac{da^-_\tau}{dt}\Big].
\end{equation} Assuming $a^\pm$ approach a steady state, so that their derivatives vanish at infinity, every mode except $n=\pm 1$ vanishes. We compare the Fourier coefficients of the full model to simulations of these reduced equations in Fig.~\ref{fig:fourier_coeff}A,B.

To obtain a closed-form shift we approximate the bump by a cosine, $u(x,t)\approx 2\overline{u}(t)\cos(x-s(t))$ with $\overline{u}$ real and positive, so that $\hat{u}(t,1)=\overline{u}(t)e^{-ip(t)}$. By Eq.~\eqref{fouriern} the neglected modes are forced only through the Fourier coefficients of $g$ in $x$ and carry a factor $\varepsilon$, so the profile is a cosine up to $O(\varepsilon)$ corrections. When the heterogeneity depends only on the presynaptic location, $\hat{g}(t,n;y)=0$ for $n\neq0$, no other modes are forced, and the cosine is exact at this order. For a general $g$ the cosine is only an approximation, and the closure is accurate at leading order in $\varepsilon$. Substituting into Eq.~\eqref{fourier1} and separating real and imaginary parts gives equations for the amplitude $\overline{u}$ and phase $s$, which involve the coefficients
\begin{equation*}
    C(y) = \frac{1}{2\pi}\int_{-\pi}^\pi g(x,y)\cos(2x)\,dx,\qquad S(y) = -\frac{1}{2\pi}\int_{-\pi}^\pi g(x,y)\sin(2x)\,dx,
\end{equation*}
the real and imaginary parts of $\hat{g}(t,2,y)$. The condition $2\overline{u}\cos(h)=\theta$ is required for self-consistency. To order $\varepsilon,$ $\overline{u} =\sin(\overline{a})+\frac{\sin^2(\overline{a})}{\cos(\overline{a})}\omega,$ which gives a linearized system for $(\phi,\omega).$ Expanding $\phi = \varepsilon\phi_1 + \varepsilon^2\phi_2 + o(\varepsilon^2)$ and $\omega = \varepsilon\omega_1 + \varepsilon^2\omega_2 + o(\varepsilon^2)$, with histories $\phi(t) \equiv 0$ and $\omega(t) \equiv \varepsilon\omega_0$ on $[-\tau,0]$, order $\varepsilon^2$ gives
\begin{equation}
    \phi_2' = -\phi_2 + \phi_{2,\tau}-\frac{1}{2}\omega_{1,\tau}'\,K(s),
\end{equation}
where
\begin{equation*}
    K(s)=\hat{g}(t,0,s+\overline{a})-\hat{g}(t,0,s-\overline{a})-\csc(\overline{a})\sum_{\sigma=\pm1}\mathrm{Im}\Big[\hat{g}(t,2,s+\sigma\overline{a})\,e^{i(2s+\sigma\overline{a})}\Big].
\end{equation*}
Then integrating over $t\in(0,\infty)$, approximating $\omega$ as $\omega_0H(-t)$ and linearizing $\hat{g}$, we have
\begin{equation} \label{fourier_ss}
    \phi_\infty = \frac{\varepsilon^2\omega_0}{2(1+\tau)}\,K(s).
\end{equation}

If $g=g(y),$ i.e., the heterogeneity is exclusively a function of $y,$ then the expression reduces to
\begin{equation}
    \label{fourier_ss2}
    \phi_\infty = \frac{\varepsilon^2\omega_0}{2(1+\tau)}\bigg[g(s+\overline{a})-g(s-\overline{a})\bigg],
\end{equation}
which agrees exactly with Eq.~\eqref{driftlead}, obtained from the interface equations, to order $\varepsilon^2$.

The two methods give different forms of $\phi_\infty$, one built from differences of $g$ at the corners of the square and the other from Fourier coefficients of $g$. They agree at leading order when $g$ depends only on the presynaptic position, but not in general. A dependence of $g$ on $x$ drives the higher Fourier modes at order $\varepsilon$, which the cosine closure behind Eq.~\eqref{fourier_ss} neglects, so that formula departs from the full model (Fig.~\ref{fig:fourier_coeff}C, blue). The mode equations, Eqs.~\eqref{fourier1} and~\eqref{fouriern}, make no closure and follow the full model for any $g$ (Fig.~\ref{fig:fourier_coeff}C, crosses). Eq.~\eqref{exactshift} is not restricted to small $\varepsilon$ and also tracks the full model.

\section{Activity-Dependent Delays}
\label{sec:evolving}
So far the delay has been a fixed property of the pathway between two points. In real circuits it is not static. Myelination and other forms of plasticity adjust conduction delays in response to the activity they carry~\citep{fields2015,pajevic2014,noori2020}, so the heterogeneity of the delays may respond to the demands of propagating activity through the network. To explore this possibility, we let the delay of signals originating from location $x$ evolve with the activity there and consider the model
\begin{align*}
    &u_t(x,t) = -u(x,t) + \int_{-\pi}^\pi w(x-y)H\big(u(y,t-\tau(y,t))-\theta\big)dy\\
    &\tau_t(x,t) = \tau_0-\tau(x,t) \bigg[1+\beta H\big(u(x,t)-\theta\big)\bigg].
\end{align*}
Here $H$ is the Heaviside function with threshold $\theta$, as in Section~\ref{sec:model}, and the delay at each location now depends on time, $\tau(y,t)$, in place of the fixed $\tau(x,y)$ of the previous sections. Active regions are driven toward the delay $\tau_1=\tau_0/(1+\beta)$ and inactive regions relax back to $\tau_0$. For $\beta>0$ activity shortens the delay, as in activity-dependent myelination, and for $-1<\beta<0$ it lengthens the delay (Fig.~\ref{fig:rates}A). This slow variable, driven by local field activity, is reminiscent of the nonlinear adaptation and short term synaptic plasticity incorporated into neural fields to produce waves, breathers and drifting bumps~\citep{hansel1998modeling,coombesowen2005,york2009recurrent,kilpatrick2010effects}.
\subsection{Stationary Bumps with Activity-Dependent Delays}
Take a stationary solution $(U(x),T(x))$ with $u(x,t) = U(x)$ and $\tau(x,t) = T(x).$ The delay is immaterial for the profile, so $U$ decouples from $\tau$ and satisfies $U(x) = \int_{-\pi}^\pi w(x-y)H\big(U(y)-\theta\big)dy.$ For a Heaviside rate with active region $(-\overline{a},\overline{a})$ this becomes $U(x) = W(x+\overline{a})-W(x-\overline{a}),$ where $W(x) = \int_0^xw(y)dy.$ For cosine connectivity, $U(x) = 2\sin(\overline{a})\cos(x),$ and self-consistency gives the narrow half-width $\overline{a} = \frac{1}{2}\arcsin(\theta)$ and the wide half-width $\frac{\pi}{2}-\frac{1}{2}\arcsin(\theta).$ The stationary delay is nontrivial, since the active region and its complement settle to different delays,
\begin{equation*}
    T(x) = \frac{\tau_0}{1+\beta H\big(U(x)-\theta\big)} = \begin{cases}
        \frac{\tau_0}{1+\beta}, &\; x \in (-\overline{a},\overline{a})\\
        \tau_0, &\; x \not\in (-\overline{a},\overline{a})\\
    \end{cases}
\end{equation*}
\subsection{Stability Analysis}
Consider solutions to the activity-dependent delay model of the form $u(x,t) = U(x) + \mu\psi(x,t)$ and $\tau(x,t) = T(x) + \mu\chi(x,t),$ where $\mu$ is a small amplitude. Substituting into the full model and dividing through by $\mu$, we find
    \begin{align*}
        \psi'(x,t) &= -\psi(x,t) + \frac{1}{\mu}\int_{-\pi}^\pi w(x-y)\bigg[H\big(U(y)+\mu\psi(y,t-T(y)-\mu\chi(y,t))-\theta\big)-H\big(U(y)-\theta\big)\bigg]dy\\
        \chi'(x,t) &= -\chi(x,t)\bigg[1+\beta H\big(U(x)+\mu\psi(x,t)-\theta\big)\bigg].
    \end{align*} We take $\beta > -1$, so that $\tau_1 \equiv \frac{\tau_0}{1+\beta}$ is the stationary delay within the active region, shorter than $\tau_0$ for $\beta>0$ and longer for $\beta<0$. We first consider $t < \min(\tau_0,\tau_1).$ Over this interval, the delay ``sees'' the initial condition (which we assume to be the stationary bump at $0$) regardless of where the active region currently is, and hence the integral term vanishes and we find $\psi' = -\psi,$ and the perturbation begins to relax back to zero. To describe later times we must treat the piecewise smoothness of the Heaviside function with care and account for the delay perturbation $\chi$.

    Because $H$ is discontinuous, the bracket in the equation for $\psi$ vanishes except for locations in a layer of width $O(\mu)$ around each stationary edge. Whether a location in this layer switches depends on the sign of the edge displacement $\psi(\pm\overline{a},t)$, so the linearized system is piecewise linear and not smooth. The same structure arises for bumps in neural fields with nonlinear adaptation~\citep{kilpatrick2010stability}. A location in the layer changes its delay by an $O(1)$ amount when it switches, so we cannot treat $\chi$ as small there and must follow it.

\begin{figure}[t!]
    \centering
        \includegraphics[width=\textwidth]{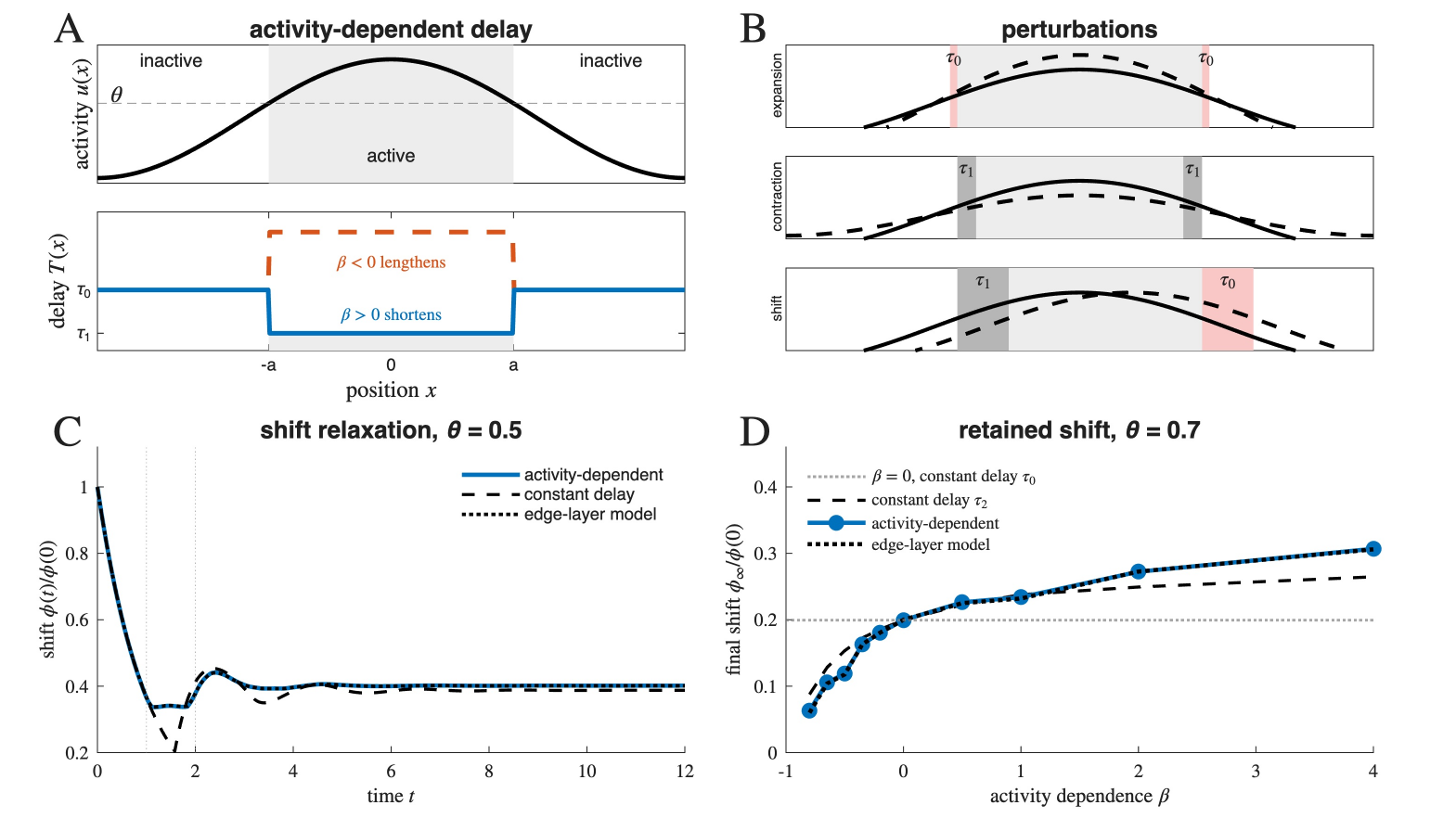}
        \caption{{\bf Perturbations of a bump with an activity-dependent delay.} {\bf A.} A stationary bump with its active region shaded (top) sets the delay $T(x)$ (bottom), which is shorter in the active region for $\beta>0$ (solid) and longer for $\beta<0$ (dashed). {\bf B.} Expansion, contraction, and shift of the bump (dashed). Signals from the layers swept by the edges carry the delay $\tau_0$ outside the stationary edge and $\tau_1$ inside. {\bf C.} Shift of the bump after a shift perturbation, normalized by its initial value, from simulations of the full model (solid), the constant delay $\tau_2$ (dashed), and the edge-layer model (dotted). {\bf D.} Final displacement $\phi_\infty$ per unit initial shift against $\beta$, from simulations of the full model for the activity-dependent delay (solid) and the constant delay $\tau_2$ (dashed), with the edge-layer model (dotted) and the constant delay $\tau_0$ (gray dotted). Without delay the shift is retained in full, $\phi_\infty/\phi(0)=1$. In {\bf A}--{\bf C} $\tau_0=2$ and $\tau_1=1$ ($\beta=1$), and the perturbation has size $0.1$. In {\bf D} $\tau_0=4$, $\theta=0.7$, and the perturbation has size $0.05$.}
    \label{fig:rates}
    \vspace{-4mm}
\end{figure}

    Let $v_\pm(t)=\psi(\pm\overline{a},t)$ be the displacements of the two edges. A location in the layer around an edge is active when the displaced edge lies beyond it, and its delay obeys the activity-dependent rule above, starting from $\tau_0$ outside the stationary edge and $\tau_1$ inside. If each location keeps the delay of the side of the edge where it lies, the edge is driven by its own displacement at the delayed time, $v_\pm(t-\tau_\pm)$, where $\tau_\pm=\tau_0$ for $v_\pm>0$ and $\tau_\pm=\tau_1$ for $v_\pm<0$, so the edge moves outward after the delay $\tau_0$ and inward after $\tau_1$, and the delayed terms are absent for $t<\tau_\pm$. If the delays of the locations relax, $v_\pm(t-\tau_\pm)$ is replaced by the signed length of the part of the layer that is active at its delayed time, counted positively outside the stationary edge and negatively inside it. To first order in $\mu$ and as in Section~\ref{sec:stability},
    \begin{equation*}
        \psi'(x,t) = -\psi(x,t)+\gamma\Big[v_+(t-\tau_+)\,w(x-\overline{a})+v_-(t-\tau_-)\,w(x+\overline{a})\Big],
    \end{equation*}
    and evaluating at $x=\pm\overline{a}$ gives $v_\pm'(t)=-v_\pm(t)+\gamma\big[w_0\,v_\pm(t-\tau_\pm)+w_2\,v_\mp(t-\tau_\mp)\big]$. This edge-layer model is closed once the delays of the layer locations are specified, and the fixed-delay case above is the special case in which each location keeps its starting delay. This fixed-delay system is piecewise linear. The signs of $(v_+,v_-)$ divide the plane into four quadrants, and each quadrant has its own linear equation (Fig.~\ref{fig:rates}B). For an \emph{expansion}, $v_\pm>0$ and
    \[
        \mathbf{v}'(t) = -\mathbf{v}(t)+\boldsymbol{\Gamma}\,\mathbf{v}(t-\tau_0),\quad
        \boldsymbol{\Gamma}=\gamma\begin{bmatrix}w_0&w_2\\w_2&w_0\end{bmatrix}.
    \]
    For a \emph{contraction}, $v_\pm<0$ and the same equation holds with $\tau_1$ in place of $\tau_0$. For a \emph{shift}, $v_+>0$ and $v_-<0$, the two edges have different delays,
    \begin{gather*}
        \mathbf{v}'(t) = -\mathbf{v}(t)+\boldsymbol{\Gamma}_+\mathbf{v}(t-\tau_0)+\boldsymbol{\Gamma}_-\mathbf{v}(t-\tau_1),\\
        \boldsymbol{\Gamma}_+=\gamma\begin{bmatrix}w_0&0\\w_2&0\end{bmatrix},\qquad
        \boldsymbol{\Gamma}_-=\gamma\begin{bmatrix}0&w_2\\0&w_0\end{bmatrix},
    \end{gather*}
    and the opposite shift, with $v_+<0$ and $v_->0$, is analogous with the two delays exchanged. Each equation holds only inside its quadrant. When a trajectory crosses an axis, one of the signs changes and the local linear dynamics switch to those of the new quadrant, with the history carried across. The edge-layer model is therefore a switching system, and a single perturbation can pass through several cases in time. The fixed-delay equations describe each quadrant while the trajectory stays in it. The edge-layer model used in Fig.~\ref{fig:rates}C,D, and the full model itself, instead let the delay of each location relax and follow the switching automatically. For comparison, a constant-delay network obeys $\mathbf{v}'=-\mathbf{v}+\boldsymbol{\Gamma}\mathbf{v}(t-\tau_2)$, with the delay set to the mean of the stationary delay,
    $$\tau_2  = \frac{1}{2\pi}\int_{-\pi}^\pi T(x)dx = \frac{\overline{a}}{\pi}\tau_1 + \frac{\pi-\overline{a}}{\pi}\tau_0.$$
    The matrix $\boldsymbol{\Gamma}$ has the eigenvector $(1,1)$, a width perturbation, with eigenvalue $\gamma(w_0+w_2)$, and the eigenvector $(1,-1)$, a shift, with eigenvalue $\gamma(w_0-w_2)=1$. Hence expansions, contractions and the constant-delay network relax at a rate $\lambda$ that solves $\lambda=-1+\gamma(w_0+w_2)e^{-\lambda\tau}$, with $\tau=\tau_0$, $\tau_1$ and $\tau_2$ respectively. A shift in the constant-delay network obeys $\lambda=-1+e^{-\lambda\tau_2}$, which has a zero root and damped oscillatory roots, while in the activity-dependent network it obeys $(\lambda+1-\gamma w_0e^{-\lambda\tau_0})(\lambda+1-\gamma w_0e^{-\lambda\tau_1})=\gamma^2w_2^2e^{-\lambda(\tau_0+\tau_1)}$. The real parts of the dominant nonzero roots give the relaxation rates.

    We test these closures against the full model, where the cosine kernel confines $u(x,t)$ to the form $a(t)\cos x+b(t)\sin x$ for initial data of that form, and after a transient otherwise. The model then reduces to $a(t)$, $b(t)$ and one delay per location, and the width and shift of the bump follow from $a$ and $b$. Width perturbations are barely affected by the delay. The feedback onto the width mode is proportional to $\gamma(w_0+w_2)$, which is small for small $\theta$, so the width relaxes at a rate close to $-1$ whatever the delay. Shift perturbations are affected more. The constant-delay network relaxes through damped oscillations, whereas the activity-dependent network damps them faster (Fig.~\ref{fig:rates}C). The edge-layer model reproduces this relaxation and the displacement at which the shift settles. This displacement depends on the sign of $\beta$ (Fig.~\ref{fig:rates}D). When activity shortens the delay, the bump retains more of an initial shift than with a constant delay of the same mean. When activity lengthens the delay, it retains less, and the activity-dependent delay anchors the bump nearer its original position than either constant delay. The same analysis holds for $\beta<0$, where the edge-layer model again agrees with simulations of the full model and the fixed-delay system is less accurate.

\section{Discussion}
We studied how a spatially heterogeneous delay shapes the stability and long-term location of bump attractors in a neural field. We showed that the stationary form of bumps is unaffected by the delay, so the manifold of bump positions remains continuous, but that the dynamics near them are biased when the delay is spatially heterogeneous. A weak heterogeneity couples perturbations of the position of a bump to perturbations of its width, so that even a symmetric width perturbation leaves the bump at a different location. The final shift is set by the difference in delay heterogeneity between the two edges of the bump. Linearizing the interface equations gives this shift in closed form in terms of the four delays between the edges of the bump, and a Fourier expansion gives a second approximation for weak heterogeneity. The two agree to second order when the heterogeneity depends only on the presynaptic position. A delay that evolves with activity leaves the form of the bump and its continuum unchanged but alters its local stability. It leaves the relaxation of width perturbations nearly unchanged, damps the oscillatory relaxation of shift perturbations faster when activity shortens the delay, and reduces the displacement a bump retains when activity lengthens it.

These results suggest that spatial heterogeneity in delays may bias persistent activity as heterogeneity in synaptic weights and inputs does, which can pin bumps, reduce their diffusion, and cause drift~\citep{renart2003,kilpatrick2013wandering,kilpatrick2013optimizing}. A delay differs in that it leaves the continuous manifold of bump solutions intact. It changes where perturbed bumps settle, but it does not break symmetry along the ring to isolate preferred positions. The drift we find follows a perturbation of the width and is small, so it may contribute to the systematic errors in remembered features that accompany trial-to-trial drift of the bump~\citep{wimmer2014bump}. Delayed coupling is known to reduce the variability of the position of a bump in layered fields~\citep{kilpatrick2015delay}, and heterogeneous delays could add a deterministic bias to this effect. Complementarily, activity-dependent myelination provides a biological route to delays that adapt to the history of activity~\citep{fields2015,nguyen2026}, and our results indicate that such adaptation could stabilize a bump against perturbations by speeding its recovery and anchoring it near its original position, as in recent models of adaptive delays in spiking networks~\citep{coombes2026adaptive}.

A number of extensions to this work warrant further investigation. We plan to extend the model to stochastic neural fields with heterogeneous delays, where the effective diffusion of the bump could depend on its position~\citep{bressloff2011,kilpatrick2013wandering}. We expect that a full account of the impact of delays will require higher order analyses. These would track the relaxation of width perturbations together with the drift, which exposes the local effects of the heterogeneity. We assumed an even connectivity with lateral inhibition that supports a single bump~\citep{amari1977}. Cosine connectivity is used only for the closed-form half-widths and for the Fourier reduction, and connectivities with more Fourier modes could be treated by keeping more modes. The reduced system assumes a weak heterogeneity of the delay and treats the centroid of the bump as fixed while the width relaxes. The linearization requires the delay to be continuous with a bounded slope and the perturbations to be small, so that the delayed active region is connected. Large perturbations on a steeply varying delay would need a different treatment. Two-dimensional fields are a further extension~\citep{coombes2012interface}. A full account of traveling waves or breathers that delays or their plasticity might support, alongside adaptation~\citep{coombes2005,bressloff2011}, is left for future work. The piecewise linear system that emerges when stationary bumps are perturbed under activity-dependent delays also merits closer study, and methods for piecewise smooth dynamical systems~\citep{dibernardo2008} could sharpen our estimates of the long-term behavior.

\section*{Statements and Declarations}
\paragraph{Funding.}
This work was supported by the National Science Foundation (award 2616531).

\paragraph{Competing interests.} % must also be entered in the submission interface
The authors have no relevant financial or non-financial interests to disclose.

\paragraph{Author Contributions.} % must also be entered in the submission interface
NP: conceptualization, methodology, software, formal analysis, investigation, writing (original draft). ZPK: conceptualization, methodology, supervision, funding acquisition, writing (review and editing).

\paragraph{Data Availability.}
The simulation code used to produce the figures is available at \url{https://github.com/zpkilpat/heterogeneous-delay-bump-attractors}.

\paragraph{Use of large language models.} The authors used Claude (Anthropic) to proofread the manuscript and to debug the simulation code. The authors reviewed all output and take responsibility for the content of the paper.

\bibliographystyle{sn-basic}
\bibliography{references}

\end{document}